\pdfoutput=1
\documentclass[journal]{IEEEtran}
\usepackage{amsmath,amssymb,graphicx,booktabs,cite}
\newcommand{\abs}[1]{\left|#1\right|}
\begin{document}
\title{Net Power Through a Rydberg-Atom Waveguide Cell From the Standing-Wave Envelope: A Quantum Anchor for Bolometric Efficiency}
\author{Patricio~Greco,~\IEEEmembership{Member,~IEEE}
\thanks{Corresponding author: Patricio Greco, patricio\_greco@me.com.}\thanks{P. Greco is an independent researcher, Buenos Aires, Argentina (ORCID 0000-0002-4255-7558).}}
\maketitle

\begin{abstract}
To realize a microwave power standard that does not depend on calorimetric measurements but is referred to atomic quantities, Rydberg atoms are used inside a waveguide device operating in the fundamental TE$_{10}$ mode. The cell dominates the measurement uncertainty, since the measurement depends on the amplitude of the electric field along the reading beam and the standing wave produces a considerable variation of that amplitude. This letter shows that this variation is precisely the measurement: by measuring the edges of the Autler--Townes spectrum, the maximum and minimum values of the modulus of the electric field, $E_{max}$ and $E_{min}$, are determined, which gives $P=K\,E_{max}E_{min}$, where $K=(ab/4)\sqrt{\varepsilon_0/\mu_0}\sqrt{1-(f_c/f)^2}$. The reading beams are arranged obliquely, with the polarization along the field to $98\,\%$, and they sample three periods of the envelope at 19.6\,GHz. A thermistor mount is installed as the device under calibration and also serves as the load; with the modeled cell and measurements of a WR-42 sensor, expanded uncertainties of 2.4 to $2.6\,\%$ ($k=2$) are obtained for its effective efficiency at four frequencies.
\end{abstract}


\section{Introduction}
A radio-frequency (RF) electric field of amplitude $E$ in a cell with Rydberg atoms in which optical transparency is induced (electromagnetically induced transparency, EIT) produces an Autler--Townes (AT) splitting $\Delta f_m$; the two are proportional according to $E=2\pi(\hbar/\wp)\,D\,\Delta f_m$, with $\wp$ the dipole moment of the RF transition, $\Delta f_m$ measured in the probe scan and $D=\lambda_p/\lambda_c$ the ratio of the wavelengths of the probe and coupling lasers, due to the counter-propagating configuration \cite{sedlacek2012}. Mounting a cell with cesium vapor inside a waveguide turns this property into a tool for measuring power. In the ideal case without reflections, the power is $P=E_0^2\,K$, where $E_0$ is the amplitude of the electric field at the center of the guide and $K$ is given in Section~\ref{sec:law} \cite{holloway2018}. To contain the vapor, two dielectric windows have to be mounted, which introduce a standing wave and form a Fabry--P\'erot cell. The published data are a $5\,\%$ uncertainty in the field, determined mainly by the windows of the cell, and an agreement with a conventional power meter within 0.2 to 1.1\,dB \cite{simons2018}. In waveguide, it is reported that the standing wave distorts the line and that in practice it is eliminated with tuners on both sides of the cell \cite{holloway2018,rotunno2023}, readjusted at each frequency; the adjustment is also reported to be very sensitive \cite{simons2018}.

In this work, the net power is obtained from the standing wave itself (Section~\ref{sec:law}) and, with a considerable simplification of the waveguide couplers and bends, it is read with oblique beams (Section~\ref{sec:edges}). With a thermistor mount as the device under calibration and as the load, its effective efficiency is obtained (Section~\ref{sec:bolo}).

\section{The Envelope Law}\label{sec:law}
In a rectangular waveguide of width $a$ and height $b$ operating in the fundamental TE$_{10}$ mode, the solution of the wave equation for the electric field is
\begin{equation}
E_y(x,z)=\sin\frac{\pi x}{a}\left[E^+e^{-j\beta z}+E^-e^{j\beta z}\right],
\end{equation}
where $\beta=k_0\sqrt{1-(f_c/f)^2}$ is the phase constant, $k_0$ the free-space wavenumber and $f_c$ the cutoff frequency. The cell is bounded by two windows, nominally transparent at the operating frequency, with an arbitrary load at the output. The amplitudes of the incident and reflected fields, $E^+$ and $E^-$, are related by the reflection coefficient $\Gamma_{in}$ looking toward the load, $E^-=\Gamma_{in}E^+$. The windows introduce reflections; accordingly, $\Gamma_{in}$ includes the reflection of the output window and that of the load. The net power through the cell is therefore the difference between the powers of the two waves,
\begin{equation}
P=\frac{ab}{4}\frac{\beta}{\omega\mu_0}\left(\abs{E^+}^2-\abs{E^-}^2\right)=K\left(\abs{E^+}^2-\abs{E^-}^2\right),
\label{eq:pnet}
\end{equation}
where $K=(ab/4)\sqrt{\varepsilon_0/\mu_0}\sqrt{1-(f_c/f)^2}$. The field is taken at its transverse maximum, $x=a/2$, which is where the laser beams cross the cell. There the modulus of the electric field varies, because of the standing wave, between two values $E_{max}$ and $E_{min}$,
\begin{equation}
E_{max}=\abs{E^+}\left(1+\abs{\Gamma_{in}}\right),\qquad E_{min}=\abs{E^+}\left(1-\abs{\Gamma_{in}}\right).
\label{eq:ext}
\end{equation}
From \eqref{eq:pnet} and \eqref{eq:ext},
\begin{equation}
P=K\,E_{max}E_{min}.
\label{eq:law}
\end{equation}
Equation \eqref{eq:law} is the counterpart of the slotted-line relation $P=V_{max}V_{min}/Z_0$, applied to the atoms. The reflection coefficient is implicit in the product of the field amplitudes; in this way $P$ is obtained without knowing $\Gamma_{in}$. This power is the same through every transverse plane of the cell if the cell is lossless; if the loss is small, the power delivered to the load can be approximated as
\begin{equation}
P_L=P\,(1-\delta),
\label{eq:delta}
\end{equation}
where $\delta$ represents the relative power loss between the plane of the reading and that of the load. This quantity is small and can be estimated by simulation or by a careful vector network analyzer (VNA) measurement before the cell is filled; for copper walls and silica windows it is of the order of $10^{-3}$. For stainless-steel walls the modulus of the reflection falls by $2\alpha L$, with $\alpha$ the attenuation constant and $L$ the length: 2\,\% in 34\,mm, against 0.3\,\% in copper. The power given by \eqref{eq:law} then takes values intermediate between the net powers at the input and at the output of the cell; this effect is included in $\delta$. Differentiating $K$ gives the sensitivity $dK/K=\bigl[1+\tfrac{(f_c/f)^2}{1-(f_c/f)^2}\bigr]\,da/a+db/b$, which is used in the uncertainty evaluation.

\begin{figure*}[t]\centering\includegraphics[width=0.95\textwidth]{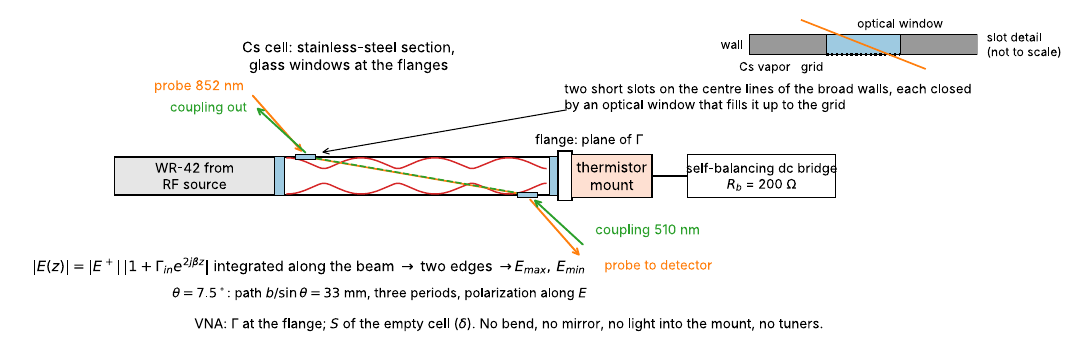}
\caption{Proposed model. The probe beam interacts with the atoms, which read the envelope of the field along an oblique path; it passes through the waveguide by two slots designed as specified in Section~\ref{sec:edges}. The optical material of each window reaches the grid, to ensure that there are no regions with Rydberg atoms without the RF electric field.}
\label{fig:cell}\end{figure*}

For a modeled cell of 34\,mm with two glass windows that occupy the full cross section of the waveguide (between 1 and 2\,mm thick, $\varepsilon_r=3.8$--$4.6$), the windows produce an $\abs{S_{11}}$ of 0.5--0.85 and a ratio of electric-field amplitudes $E_{max}/E_{min}=4$--$8$ with a matched load at 19.6\,GHz. This is what the tuners of the original scheme cancel, and what need not be known when \eqref{eq:law} is used. Fig.~\ref{fig:cell} shows the chain.

\section{Reading the Extrema}\label{sec:edges}
\begin{figure}[t]\centering\includegraphics[width=0.92\columnwidth]{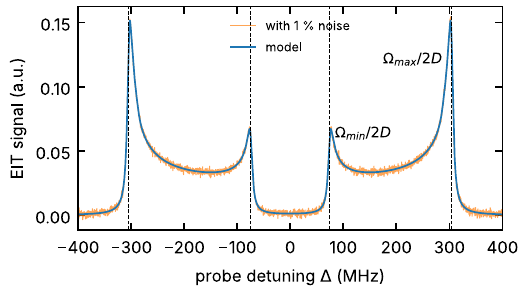}
\caption{Autler--Townes spectrum integrated along the oblique beam, without the Doppler envelope, for a standing wave with $\abs{\Gamma_{in}}=0.61$ and an incident level of $-10$\,dBm.}
\label{fig:at}\end{figure}

Previous waveguide realizations \cite{holloway2018} show the measurement cell with the beams along the axis. Here a reconfiguration with oblique propagation is proposed, similar to the way gas-discharge tubes were arranged in waveguide noise sources: the beams counter-propagate from the center line of one of the walls of dimension $a$ to the center line of the other. The angle of the beams is $\theta=7.5^\circ$ with respect to the propagation axis. To give the beams access to the guide, two 0.5\,mm slots are cut at $x=a/2$, one in each wall, so that the surface current of the guide is not disturbed; in addition, a grid with a pitch much smaller than the RF wavelength is mounted over each slot. The beams cross the interior of the guide at $82.5^\circ$ from the normal to the walls of width $a$. The slots are filled with an optical material up to the plane of the grid, which avoids cesium vapor outside the waveguide, where the RF field would decay approximately exponentially and would affect the measurement. The reflections at the optical windows reduce the optical signal but do not change the reading; the material of these windows and the surface treatment required to reduce these effects are left for the construction stage of the cell. The physical path of the beam is $b/\sin\theta=33$\,mm, compatible with the space available in the cell. The polarization, perpendicular to the beam in the plane that contains the electric field $E$, is along $E$ to $\cos^2\theta=98.3\,\%$; the two tilted beams populate the $\abs{m_J}=3/2$ sublevels to $3.5\,\%$, which is a known component of the spectrum. No light enters the mount, and the power exchanged between the cesium atoms and the guide is bounded by $N_Rhf\gamma/2$, of the order of $10^{-12}$\,W for $N_R\approx3\times10^4$ Rydberg atoms with a dephasing rate $\gamma/2\pi\approx1$\,MHz, $10^{-8}$ of the incident power. The field is nominally uniform along $y$ and the beam passes through the center of the guide at $x=a/2$; the alignment of the beam with the propagation direction of the waveguide is included in the budget as a source of uncertainty. The EIT signal is then the integral along the beam of the local response \cite{rotunno2023}, with a local AT splitting $\Omega(z)=\wp\abs{E(z)}/\hbar$, over $\Delta z=b/\tan\theta=32.8$\,mm, that is, $2\beta\Delta z/2\pi=3.0$ periods of the envelope at 19.6\,GHz and 4.9 at 26.5\,GHz. For an integer number of periods the phase $2\beta z$ is sampled uniformly, and the distribution of $\Omega$ along the beam is
\begin{equation}
\rho(\Omega)\propto\frac{\Omega}{\sqrt{(\Omega^2-\Omega_{min}^2)(\Omega_{max}^2-\Omega^2)}},
\end{equation}
which has two integrable singularities, at $\Omega_{min}=\wp E_{min}/\hbar$ and $\Omega_{max}=\wp E_{max}/\hbar$. The convolution of $\rho$ with the line shape of a single position has four steep edges, at $\pm\Omega_{min}/2$ and $\pm\Omega_{max}/2$, which are read at $\pm\Omega_{min}/2D$ and $\pm\Omega_{max}/2D$ in the probe scan (Fig.~\ref{fig:at}).

The edges are located far better than the width of a line. With a Lorentzian line of 8\,MHz full width in the probe scan, 3.0 periods, noise of $1\,\%$ of the peak and a least-squares fit of $(\Omega_{max},\Omega_{min})$, the relative standard deviation over 200 replicas is $0.014\,\%$ in $E_{max}$ and $0.12\,\%$ in $E_{min}$ at a power level of $-20$\,dBm with $\abs{\Gamma_{in}}=0.61$, and $0.004\,\%$ and $0.033\,\%$ respectively at $-10$\,dBm. The geometric mean $\sqrt{E_{max}E_{min}}$, whose square enters \eqref{eq:law}, is then determined to $0.06\,\%$ and $0.017\,\%$ respectively, with a bias below $10^{-4}$. The lower edge is the weakest, and it clearly improves as the incident power increases. The level is set by the atoms: the splitting must greatly exceed the width of a line and, at the same time, remain well below the spacing of the neighboring Rydberg levels, which sets a range from $-20$ to $-10$\,dBm in WR-42. Below, the relative standard uncertainty $r$ of each extremum is the value demonstrated for an AT splitting read between two peaks, $0.7\,\%$ ($0.5\,\%$ per peak) \cite{simons2018emc}, and the frequency scale of the probe scan, common to the two extrema, enters $P$ as $2u_s$ with $u_s=0.2\,\%$ \cite{anderson2019}.

\begin{figure}[t]\centering\includegraphics[width=0.84\columnwidth]{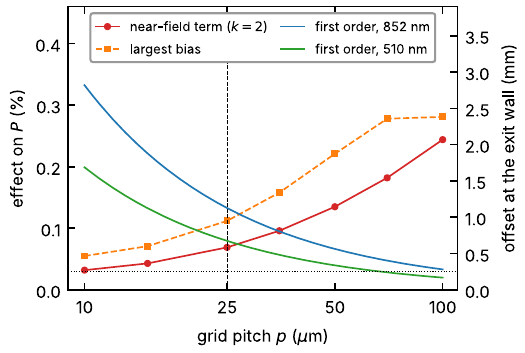}
\caption{Trade-off analysis for the dimensioning of the grid. Dashed line: adopted pitch; dotted line: half-width of the slot.}
\label{fig:grid}\end{figure}

There is a trade-off between the size of the grid that shields the beam slots and the diffraction it produces. For a pitch $p$ between strips of width $w$, the effect on the power measurement, which comes from the variation of the electric-field amplitude near the strips, and the lateral offset of the diffracted beam at the exit wall were simulated. From this calculation a pitch of 25\,$\mu$m is obtained as the compromise value, as Fig.~\ref{fig:grid} shows. Here $w/p=0.1$. The metal strips are parallel to the propagation axis of the waveguide, to give continuity to the surface current. The near-field term amounts to $0.07\,\%$ ($k=2$), and the first diffraction orders reach the exit wall at 1.13\,mm (852\,nm) and 0.67\,mm (510\,nm) from the center line, outside the slot.

\section{Calibration of a Bolometric Sensor}\label{sec:bolo}
The load is the thermistor mount, which is in turn the device under calibration. The resistance set by the dc bridge is $R_b$, with a reflection coefficient $\Gamma$ at the flange. With $P_{sub}$ defined as the power substituted in the sensor, its effective efficiency is
\begin{equation}
\eta=\frac{P_{sub}}{P_L}=\frac{P_{sub}}{K\,E_{max}E_{min}\,(1-\delta)},
\label{eq:eta}
\end{equation}
where $P_L$ is the net power at the flange; $\eta$ is referred to this power. The substitution takes place in the same thermistor, at the level set by the atoms: the thermistor dissipates a power of the order of ten milliwatts while receiving about $60\,\mu$W. The additional heating produces a new point of balance in the dc bridge, and the meter computes the change of the dc power as $P_{sub}$. Linearity is ensured by the substitution principle itself and because the input power is a fraction of the power dissipated by the thermistor at its operating point. The traceability chain is $\wp\to E_{max},E_{min}\to P\to\eta$; the SI enters through the atomic constant. The cell introduces $\delta$, and no calorimeter is used. The measurement frequency is resonant with the Rydberg transition; the anchor is therefore available at the discrete frequencies of the atomic pairs, that is, four frequencies in WR-42 with the $n\mathrm{D}_{5/2}$--$(n+1)\mathrm{P}_{3/2}$ series of \cite{holloway2018} ($n=31$ to 34).

The bridge of the meter is set to $R_b=200\,\Omega$, which corresponds to the operating point recommended by the manufacturer. The exact value of this resistance is used only in the computation of the substituted power, since the effective efficiency of the sensor is practically insensitive to the variation of $R_b$ \cite{greco2026wg}.

As a proposal for future work, values at intermediate frequencies can be calculated with the efficiency formula of Kerns \cite{kerns1949}, in which the efficiency of the sensor is calculated as $\eta=F(X,f)\,G(\Gamma)$, where $X$ are parameters of the thermistor and $G$ is a function of the reflection coefficients of the sensor alone, measured at three bridge resistances. Based on the data of \cite{greco2026wg}, the values of $F$ lie between 9.3 and 10.5 and can be approximated by a straight line. With the measured values of the effective efficiency, the coefficients of a straight line $F=F_0+F_1f$ are obtained by least squares. A Monte Carlo evaluation with the available data gives an additional expanded uncertainty of 0.1 to $0.8\,\%$ ($k=2$).

\section{Feasibility}\label{sec:feas}
The proposal was evaluated with measured data: the reflection coefficients of a representative WR-42 sensor, waveguide specimen 1 of \cite{greco2026wg}, at 716 frequencies between 18 and 26.5\,GHz, with $R_b=200\,\Omega$. The efficiencies were taken from \cite{greco2026wg}. The cell is the body modeled in Section~\ref{sec:law}, connected at the flange of the sensor; the parameters of the windows were varied in two cases: 1\,mm of fused silica ($\abs{S_{11}}\approx0.5$) and 2\,mm of borosilicate ($\abs{S_{11}}\approx0.85$). The envelope inside the cell, its extrema and the power at the flange were calculated exactly; the laboratory procedure \eqref{eq:eta} is then applied with $\delta$ taken from the model. The uncertainties were propagated by Monte Carlo with an incident power of $-10$\,dBm, $u(\wp)/\wp=0.1\,\%$ \cite{simons2018emc,sibalic2017}, $r=0.7\,\%$ applied independently to each extremum, $u_s=0.2\,\%$ common to both, $u(\delta)=0.1\,\%$ absolute, $u(a)=u(b)=2\,\mu$m, and the beams centered to $u(x_0)=0.1$\,mm; this value produces variations in $\sin(\pi x_0/a)$ about $x_0=a/2$, that is, of second order, with a mean of $0.09\,\%$, corrected, and a spread of $0.25\,\%$ ($k=2$). The temperature of the cell is known to 10\,K (stainless steel), and $u(P_{sub})/P_{sub}=0.5$--$0.65\,\%$ for the substituted power, from the specification of the power meter \cite{keysightN432A} at a level of 49--68\,$\mu$W.

Table~\ref{tab:feas} shows the values at the four frequencies of the series of \cite{holloway2018}, taken at the nearest points of the measured data. The edge reading reproduces $\abs{\Gamma_{in}}$ within $5\times10^{-4}$ for the 1\,mm cell (silica) and $5\times10^{-3}$ for the 2\,mm one (borosilicate). The bias in $\eta$ when $\delta$ is ignored is $-\delta$ ($0.5\,\%$ for the stainless-steel cell of the model and up to $3\,\%$ for the thick lossy window); this is the reason why $\delta$ is measured. With the correction for $\delta$, the expanded uncertainty $U(\eta)/\eta$ is $2.4\,\%$ ($k=2$), with a maximum of $2.6\,\%$ at $n=33$. The uncertainty budget is the sum in quadrature of $2\sqrt2\,r$ ($2.0\,\%$), $4u_s$ ($0.8\,\%$), $4u(\wp)/\wp$ ($0.4\,\%$), $2u(P_{sub})/P_{sub}$ ($1.0\,\%$, with a peak of $1.3\,\%$ at $n=33$), $2u(\delta)$ ($0.2\,\%$), the centering of the beam ($0.25\,\%$), the grid ($0.07\,\%$), the dimensional error ($0.12\,\%$) and the temperature ($0.10\,\%$). Across the band, the values of $\delta$ range from 0.37 to $0.63\,\%$ for the cell with the thin window and from 0.4 to $3.5\,\%$ for the other. If only the power is to be determined, and not $\eta$, the result at all the frequencies is $U(P)/P=2.2\,\%$ ($k=2$): it is the budget above without $P_{sub}$ and $\delta$.

\begin{table}[t]\centering\caption{Summary of the values calculated for the feasibility analysis: the model of the stainless-steel cell with silica windows of cross section $a\times b$, 1\,mm thick, and the data of a representative sensor, waveguide specimen 1 of \cite{greco2026wg}. Incident power $-10$\,dBm; $k=2$}\label{tab:feas}
\footnotesize\setlength{\tabcolsep}{3.2pt}\begin{tabular}{@{}ccccccccc@{}}\toprule
$n$ & $f$ & $\abs{\Gamma}$ & $E_{max}/$ & $\abs{\Gamma_{in}}$ & $\delta$ & $P_L$ & $\eta$ & $U(\eta)/\eta$ \\
 & (GHz) & & $E_{min}$ & edge/mod. & (\%) & ($\mu$W) & & (\%) \\\midrule
34 & 19.624 & 0.114 & 4.12 & 0.6091/0.6088 & 0.47 & 62.6 & 0.964 & 2.43\\
33 & 21.631 & 0.215 & 5.99 & 0.7139/0.7139 & 0.57 & 48.8 & 0.969 & 2.56\\
32 & 23.911 & 0.200 & 3.57 & 0.5623/0.5619 & 0.52 & 68.1 & 0.956 & 2.40\\
31 & 26.500 & 0.095 & 3.79 & 0.5828/0.5823 & 0.46 & 65.8 & 0.924 & 2.41\\\midrule
\multicolumn{9}{@{}p{\columnwidth}@{}}{$R_b=200\,\Omega$; $r=0.7\,\%$. For $r=0.5$ and $1\,\%$, $U(\eta)/\eta$ is 2.0--2.1 and 3.1--3.3\,\%.}\\
\bottomrule\end{tabular}\end{table}

\section{Conclusion}
It has been shown that the standing wave inside the Rydberg-atom cell is not an obstacle to the calculation of the power, which $P=K\,E_{max}E_{min}$ gives exactly. The cell enters only through the loss factor $\delta$, which is measurable. With a thermistor mount as the device under calibration, which is also the load, traceability is obtained without a calorimeter, with an expanded uncertainty $U(\eta)/\eta$ of 2.4 to $2.6\,\%$ ($k=2$), and the number of frequencies can be extended by the method proposed in Section~\ref{sec:bolo} with a small increase of the total uncertainty. The windows drop out by an identity, and what remains is the reading of two spectral edges, $U(P)/P\approx2\sqrt2\,r$, the frequency scale of the scan, the atomic constant, and the cross section of the cell, a dimensional measurement.

The result is of interest to a laboratory, since what is required is basically the cell built according to this proposal, with its windows, the lasers, an N432A power meter or equivalent, the device under calibration (a K486A sensor or equivalent), a VNA and a waveguide calibration kit.

\end{document}